# Carbon naturally darkens as it browns

**Timothy A. Sipkens[1,*] Rym Mehri[1], and Joel C. Corbin[1]**

[1] Metrology Research Centre, National Research Council Canada, Ottawa, ON Canada
* timothy.sipkens@nrc-cnrc.gc.ca

Light-absorbing carbon materials (LAC) are major components of fires, soils, atmospheric haze, lakes, and oceans. Their light absorption can heat the atmosphere, melt snow, and be exploited in remote sensing to map the carbon burden of atmospheres, oceans, and even interstellar dust. This light absorption is commonly observed to be broadband at visible/near-infrared wavelengths, with a wavelength dependence, $w$, that results in brown or black colours. Empirical correlations have consistently shown that browner LAC (with higher $w$) are less light absorbing than black LAC (with low $w$). Here, we propose a physically based theory based on the Tauc model that explains this correlation. We modify Tauc theory from a two-parameter model to a single-parameter model (optical bandgap, $\lambda_g$) by anchoring the second Tauc parameter to a reference LAC material, chosen here as mature soot. The resulting model shows excellent agreement with a compilation of literature data spanning flame soot, biomass-burning and wildfire smoke, secondary organic aerosols, and soluble carbon in soils and rivers (humic and fulvic acids). The proposed theory provides a physics-based, fully differentiable formulation of LAC optical properties that can be directly implemented into Earth system models, field-data interpretation, and remote sensing retrieval algorithms.

**Keywords** – aerosol, light-absorbing carbon, Tauc theory, black carbon, brown carbon, soot, nanochar

---

## Introduction

Complex mixtures of light-absorbing carbon (LAC) are key components of interstellar dust, lakes, oceans, soils, atmospheric aerosols, and flames. Their light absorption governs radiative heating of the interstellar medium [1] as well as lake and ocean water [2]. Soil darkness acts as a historical marker for arable soil [3]; warms the atmosphere, with implications for weather and climate [4]; and is exploited by satellites to map the carbon in oceans and atmospheric aerosols. In all of these natural systems, brown or black colours result from the combined visible light absorption of myriad molecular structures [5], where darker colours are associated with larger conjugated π-bonded domains [6-9]. Quantifying this brownness is particularly important in atmospheric and aerosol science, where diverse and rapidly changing LAC sources are often observed and the impacts on climate and measurement are immediate.

In atmospheric-aerosol science, three interchangeable theoretical paradigms have been used to describe LAC. Each paradigm describes absorption using two parameters. In the MAC-AAE paradigm, light absorption is described simply in terms of a mass-normalized absorption coefficient (MAC) and a power-law fit to its wavelength dependence the absorption Angstrom exponent (AAE) [10]. The MAC-AAE paradigm has the advantage of requiring a minimal amount of information but the weakness that the MAC can be affected by particle size and shape. To overcome this limitation, the $k$-$w$ paradigm retrieves fundamental material properties in the form of the complex refractive index, $\mathbf{m}_\lambda = n_\lambda + ik_\lambda$, and replaces the AAE with the wavelength-dependence of $k_\lambda$, $w_\lambda$. The values of $k_\lambda$ and $w_\lambda$ can be computed from the MAC using an optical model. The $k$-$w$ paradigm has the advantage of relating to the underlying optical properties of an aerosol, but the weaknesses of requiring detailed knowledge of size and shape as well as assuming a power-law wavelength dependence of $k_\lambda$.

The third paradigm – Tauc theory [11,12] – can be viewed as a simplified model of the actual light–electron interactions through which absorption takes place in LAC. Tauc theory describes the absorption coefficient as a simple function of the incident photon energy, $E$,

$$\alpha = B^2 \left( E - E_{\mathrm{g}} \right)^2 / E , \tag{1}$$

The formulation requires two parameters. The first is the optical gap energy $E_{\mathrm{g}}$. This $E_{\mathrm{g}}$ reflects the difference in energy between the highest occupied and lowest unoccupied electronic energy states (normally a $\pi \rightarrow \pi^*$ electronic transition) and is thus expected to be inversely proportional to size of $\pi$-conjugated domains [13,14]. The difference between the optical gap energy, $E_{\mathrm{g}}$, and $E$ dictates the amount of light absorbed. The second, the Tauc parameter, $B$, is a material-specific constant that is often treated as a fitting parameter without physical meaning.

In this work, we develop a theory that ascribes physical meaning to the Tauc parameter by anchoring $B$ to the properties of a known carbon material. While any reference can be used, mature soot is a natural choice. This results in a single-parameter model based on an optical-gap energy $E_{\mathrm{g}}$ or an equivalent gap wavelength $\lambda_{\mathrm{g}}$. This gap wavelength explicitly links $k$ and $w$, offering a physical explanation for the strong correlation observed between them [15-18]. Additionally, to represent the chemical heterogeneity inherent to natural carbon, we treat $\lambda_{\mathrm{g}}$ as lognormally distributed with width $\sigma_{\mathrm{g}}$. This yields continuous, fully differentiable expressions for LAC absorption. We evaluate these expressions against literature data for two broad categories of LAC: the soot continuum, comprising LAC of all maturities formed in flames by oxygen-poor hydrocarbon combustion, and the char continuum, comprising LAC formed by condensed-phase carbonization of oxygen-rich precursors or by atmospheric oxidation, including secondary organic aerosol (SOA). Finally, we examine the implications of this framework for solar absorption and absorption-based measurements of mass concentration, and its use in estimating $k$ from $w$ alone, enabling quantitative interpretation of absorbance measurements without prior knowledge of LAC concentration.

# Results

Our model starts with Tauc theory, stating the imaginary refractive index in terms of wavelength:

$$k_\lambda = k_0 \left( 1 - \lambda / \lambda_{\mathrm{g}} \right)^2 \cdot \Theta \left( \lambda_{\mathrm{g}} - \lambda \right) , \tag{2}$$

where $k_\lambda$ is the imaginary refractive index at wavelength $\lambda$; $\lambda_{\mathrm{g}}$ is the optical gap wavelength, which reframes the optical gap energy, $E_{\mathrm{g}}$, in terms of a wavelength that provides some intuition given that measurements are often made as a function of wavelength; $k_0 = B^2 \hbar c / 2$ is related to the Tauc parameter; and $\Theta(\cdot)$ denotes the Heaviside function. Defining the wavelength dependence of $k$ as $w = -\mathrm{dln}k/\mathrm{dln}\lambda$, this model can be used to state an expression directly relating $k_\lambda$ to $w_\lambda$,

$$k_\lambda = k_0 \left( \frac{2}{2 + w} \right)^2 , \tag{3}$$

We further innovate in two ways. First, we treat $k_0$ as a constant that does not vary between LAC materials. Thus, a single endpoint on the brown—black soot continuum can be used to calculate $k_0$. Mature soot is a convenient choice, as $w_{soot} = 0$, such that $k_{\mathrm{soot}} = k_0$. Well-established literature values for $k_{\mathrm{soot}}$ give $k_0 = 0.89$ (± 30 %). Second, natural materials likely contain a distribution of value of $\lambda_{\mathrm{g}}$, which we model using a lognormal distribution of $\lambda_{\mathrm{g}}$ with a harmonic mean, $\langle \lambda_{\mathrm{g}} \rangle$, and geometric standard deviation (GSD), $\sigma_{\mathrm{g}}$. Analytical expressions can be derived for $k_\lambda$ and $w_\lambda$, with details presented in the Supplementary. The resultant expressions share similar forms to Eq. (2) and (3) but with incomplete squares that result in longer expressions, as shown in Methods.

## Spectral absorption model realization and validation

Figure 1a realizes the spectral imaginary refractive index for the proposed optical model at various $\lambda_{\mathrm{g}}$ and $\sigma_{\mathrm{g}}$. The model is plotted across the visible/near-infrared region of the electromagnetic spectrum, in which the Tauc model has previously been applied to LAC [11]. Higher values of $\sigma_g$ result in absorption tails, where absorption extends to longer wavelengths. Figure 1a shows that the proposed model also predicts a systematic decrease in the overall imaginary refractive index that is tied directly to the brownness (slope of the curves). This produces the relationship between $k$ and $w$ shown later in this work.

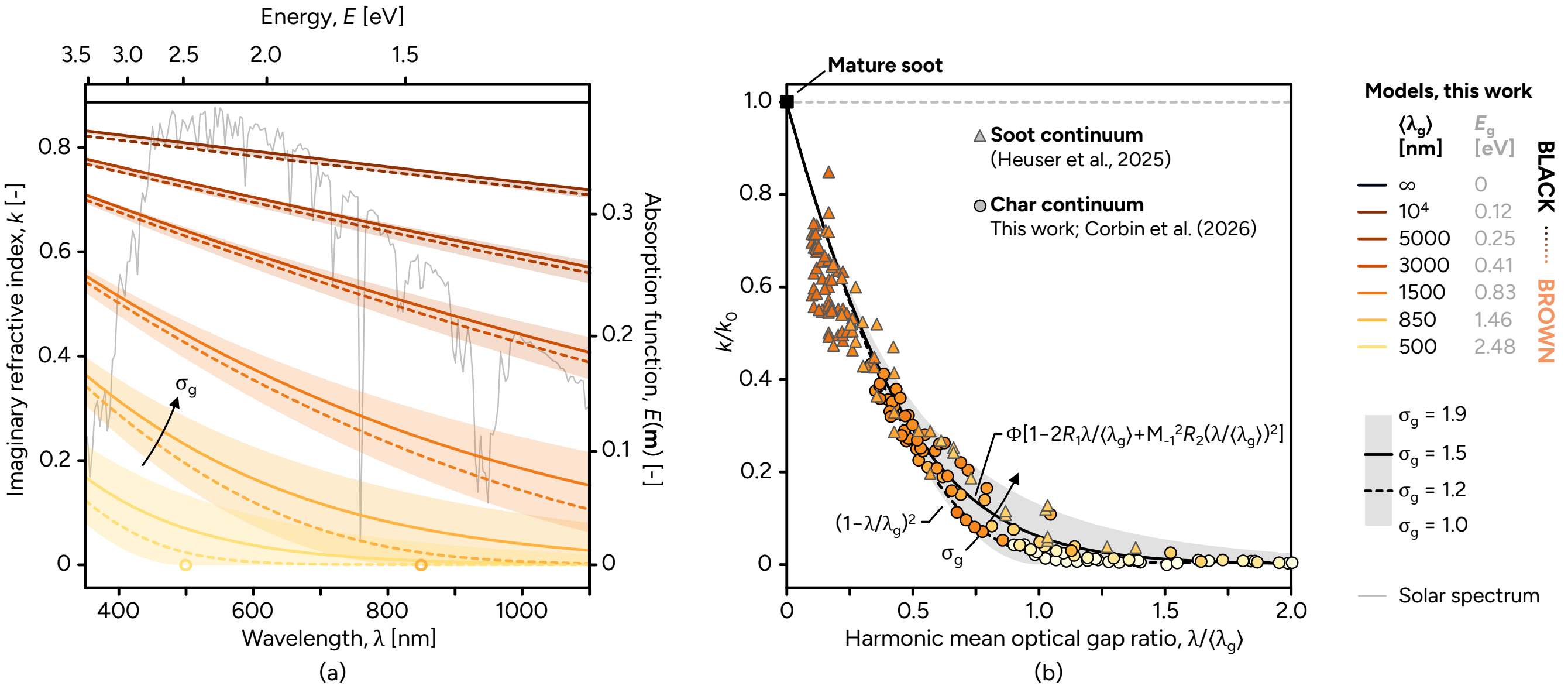

**Figure 1. Spectral absorption of brown carbon and its non-dimensional form.** (a) Model realizations of the spectral dependence of the imaginary refractive index for two values of overdispersion, $\sigma_g$, with $\sigma_g = 1$ corresponding to reformulated Tauc theory. Shaded region spans $\sigma_g = 1$ to $\sigma_g = 1.9$. For the $E(\mathbf{m}_\lambda)$ axis, it is assumed that $n_\lambda = 1.6$. The gray curve in the background denotes a reference solar spectrum (ASTM G173-03, direct) for context. Each pair of curves shares the same harmonic mean, $\langle\lambda_g\rangle$, but at lower and higher $\sigma_g$. (b) A non-dimensional version of the same curves in which each $\sigma_g$ curve collapses onto a single line by normalizing to $k_0$ and the harmonic mean of $\lambda_g$, $\langle\lambda_g\rangle$. For simplicity, the two wavelength-dependent data sets spanning the largest range of $k_{550}$ are shown, for the char (this work) and soot [19] continuums. Each condition in each study contains its own unique $\langle\lambda_g\rangle$ derived from the data.

We also note that $\lambda/\langle\lambda_g\rangle$ appears as a fixed ratio in the expressions for $k$, both before and after introducing the lognormal distribution of $\lambda_g$. As such, Figure 1a can be reframed with non-dimensionalized $x$- and $y$-axes, reducing the wavelength by the harmonic mean optical gap wavelength and reducing the imaginary refractive index by that computed for mature soot, $k_0$. This collapses each curve in Figure 1a onto a single curve, for each value of $\sigma_g$, in Figure 1b.

Figure 1b also shows the $k_\lambda$ trends for soot and nanochar. Soot data were taken from the comprehensive dataset of Heuser, et al. [19]. Nanochar data are an extension of the experiments reported by Corbin, et al. [6] to include a more comprehensive mapping of $k$-$w$ space than reported in that work. Specifically, the measurements are similar to the two temperature setpoints reported by that work but were extended with additional data taken at various intermediate setpoints using an AE33 aethalometer (Aerosol Magee Scientific) and a CAPS PMSSA monitors (Aerodyne Inc., MA, USA) operating at 450 nm. These datasets were selected for their comprehensive mapping of $k$-$w$ space, where each study reports wavelength-dependent light absorption measured at various degrees of graphitization. Data from these studies was transformed from MAC to $k_0$ using Rayleigh-Debye-Gans fractal aggregate theory (RDG-FA) for the soot data and Mie theory for the nanochar data. For both studies, we fit the spectral model, Eq. (19), to the measured data using least squares, yielding a $\langle\lambda_g\rangle$ that normalizes the x-axis. In both cases, the data collapses onto the model curves for $\lambda > 400$ nm. The presented model is not expected to be valid below $\lambda = 400$ nm, as absorption peaks for the individual conjugated domains diminish [20]. Note that this is roughly double the optical bandgap of a single aromatic ring ($\lambda_g$ ~ 214 nm, $E_g$ ~ 5.8 eV) [13,14], which represents a lower limit on the absorption. Conveniently, this lower limit also corresponds to the lower limit of the visible atmospheric window, and the model therefore describes the interaction of natural carbons with solar radiation near the Earth’s surface.

## $k$-$w$ model validation and determination of $\sigma_g$

We validated our proposed model against a compilation of literature data where both $w$ and $k$ were measured in Figure 2. We included those sources where either $k$ or MAC was measured in-situ, and where their spectral dependence was quantified either in-situ (for example, by UV/vis spectroscopy) or from particle-laden filters (e.g., with aerosol aethalometers). The data include a broad range of materials: soot and soot precursors formed during combustion [15,19,21-29]; pyrolyzed and carbonized biomass, including biomass-burning organic aerosols and their corresponding nanochar [6,17,24]; non-volatile “tarballs” formed during wildfires [30,31] and sampled over the Yellow Sea, which are likely marine-engine or coal-burning nanochar [32]; secondary organic aerosol (SOA) formed by the gas-phase oxidation of biomass-pyrolysis and pure aromatic compounds [17]; and soluble carbon from natural soil and dissolved organic matter (DOM) in freshwater (humic and fulvic acids) [9]. Studies where samples may have contained both continuums were intentionally excluded from our compilation; mixtures are discussed later.

The compiled studies used a range of methods to compute MAC and to perform optical closure. Where $k$ and $w$ were not supplied directly, Rayleigh-Debye-Gans fractal aggregate theory (RDG-FA) was applied to convert the values of MAC and AAE to $k$ and $w$ under the assumption of $n = 1.6$, $H = 1.1$, and $\rho = 1800$ $kg/m^3$ [33]. We fully acknowledge the limitations of such approach, where different values of these quantities or differences in optical closure will act to shift the data, with a particular effect on the $k$ axis. A good example of this is in the comparison of the data Cheng, et al. [15] and Saleh, et al. [18]. These data are derived from nearly identical experiments and show nearly identical trends, but with data shifted in log-log space due to differences in the optical closure (RDG-FA and Mie theory, respectively). In that specific case, we shifted the data from the latter study to be consistent with the former, resulting in the correct $k_\lambda$ for the blackest particles. The data across these studies are shown with nearly identical colors in Figure 2. The resultant data showed a high degree of overlap across the entire spectrum, loosely validating such a treatment. More generally, it can be noted that the slope of the data for studies that span the continuum are similar and are in agreement with the −2 slope expected from theory. This is a clear indication of systematic uncertainties in how the data was treated, where assumption about the optical and physical properties, the method of optical closure, and mass normalization of the absorption measurements will have a more significant impact on the intercept than the slope in log-log domains. Further unifying the studies may prove challenging, with the resultant data exhibiting scatter not only due to physical variations in the material – the differences can still exist within a single study [34] – but almost certainly due to differing assumptions in data processing between some of these studies.

Figure 2 groups these diverse materials into two broad categories [6]: flame-synthesized LAC formed from oxygen-poor hydrocarbon combustion at all maturities (the soot continuum) and LAC formed from oxygen-rich precursors, including via condensed-phase carbonization for nanochar and tarballs, and atmospheric oxidation for SOA (the char continuum). These continuums are both named for their darkest, most carbonized and graphitized endpoints. In spite of the very different chemical origins of its members (biomass-burning organics, SOA, soils, and DOM), the char continuum consistently describes LAC with high O:C elemental ratios [35,36] relative to the soot continuum, and the available data does not indicate a distinction between these subcategories.

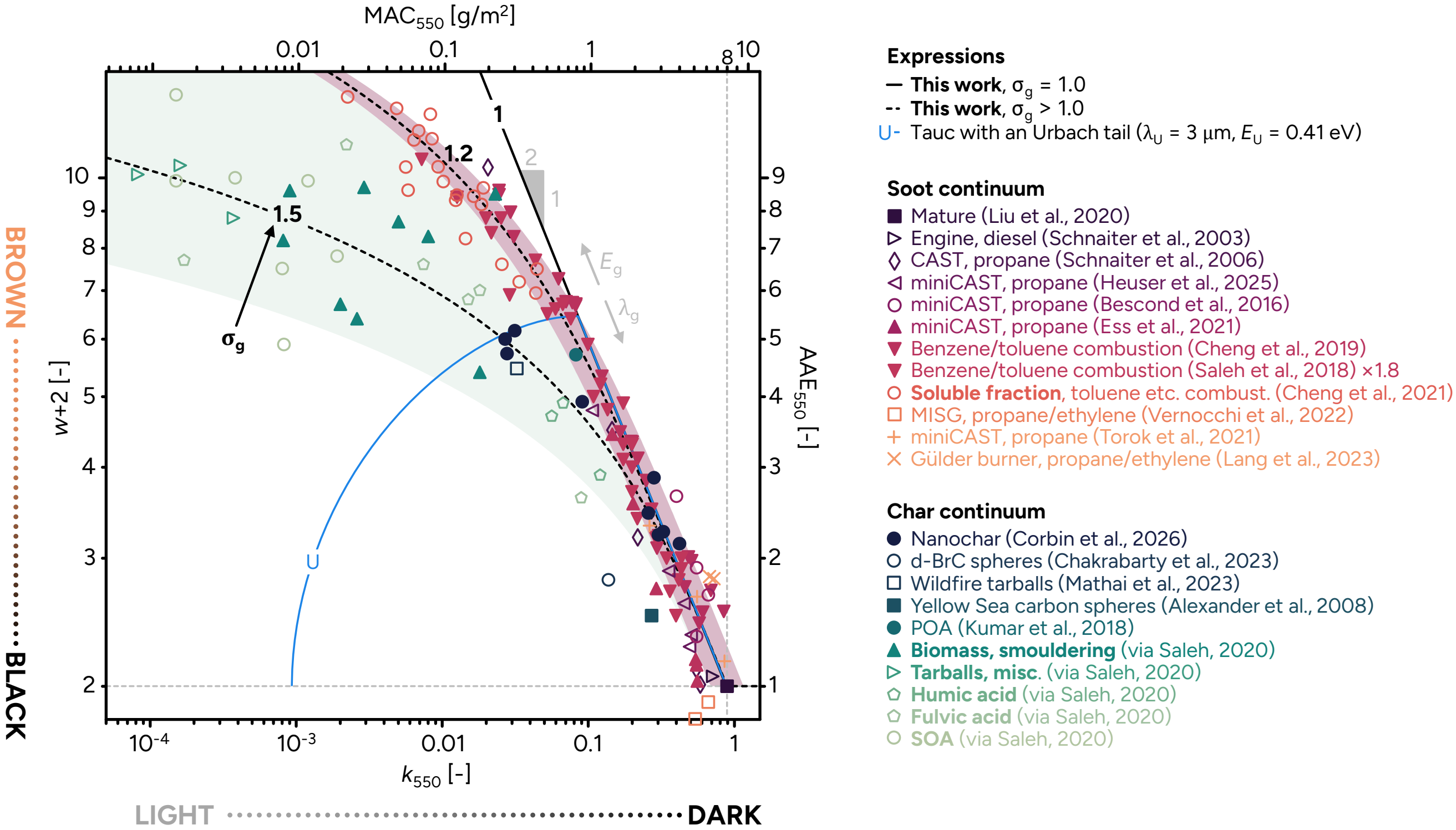

**Figure 2. Model validation using the value of the imaginary refractive index, $k_{550}$, and its the wavelength-dependence, $w_{550}$, and the value, $k_{550}$, of the imaginary refractive index alongside realizations of the model from this work.** The wavelength dependence $w$ is shifted to $w + 2$ to verify the slope of –1/2 predicted by Eq. (13). The compiled data represent $k$ and $w$ about $\lambda \approx 550$ nm and are separated into two continuums for soot (gas-to-particle flame synthesis) and char (condensed-phase carbonization of biomass-burning smoke). Miscellaneous highly oxygenated materials (humic acid, fulvic acid, secondary organic aerosol) are grouped into the char continuum. Mature soot is located at the bottom right of the image. Black lines and boldface numbers correspond to the model derived in this work and are labelled with the lognormal geometric standard deviation, $\sigma_g$, of the optical gap wavelength, $\lambda_g$. The lines at $\sigma_g = 1$, 1.2, or 1.5 represent the null hypothesis (no spread in $\lambda_g$), the soot continuum, and the char continuum, respectively. Axes are added for the absorption Angstrom exponent (AAE) and mass absorption coefficient (MAC) at a wavelength of $\lambda = 550$ nm when using RDG-FA combined with $n = 1.6$, $H = 1.1$, and $\rho = 1800$ $kg/m^3$.

The soot continuum data in Figure 2 are clustered in a relatively narrow band. This band is well described by the shaded region about the model curve with $\sigma_g = 1.2$, which represents the uncertainty in the calculated $k_0$ reference value. Uncertainties in the $MAC_{soot,550}$ for soot (± 0.7 $m^2/g$) [37] and in the value of $H$ and $\rho$ (10 % for each) lead to a total uncertainty in $k_0$ of roughly ± 30 %, which corresponds to the band shown in Figure 2. These are likely lower bounds on the current uncertainty in $k_0$, yet the shaded region includes a large fraction of the measurements.

Relative to the soot continuum, the char continuum in Figure 2 shows a greater diversity of chemical species within each sample (larger $\sigma_g$) and a greater variability between samples (greater variability in $\sigma_g$), with all samples being described by $\sigma_g = 1.5$ (± 25 %). This greater diversity and variability is not surprising, given that the category includes materials such as biomass-burning organic aerosols (BBOA), secondary organic aerosols (SOA), dissolved aquatic organic matter (DOM, fulvic acid), and soil organic matter (humic acids). Thus, this category encompasses a broad variety of molecular structures (and thus a variety in optical bandgaps and $\pi$-conjugated systems). It is remarkable that this simple theory can describe light absorption across all such species, although we note that very low values of $k_\lambda$ ($\approx 10^{-3}$ to $10^{-4}$) will correspond to regions with larger measurement uncertainties.

# Discussion

## Prior formulations: Urbach tail and BrC categorization

The present theory has the unique advantage that it naturally describes the widely observed phenomenon e.g., [38] of slowly decreasing light absorption at long wavelengths, previously accounted for using an Urbach tail [20]. As shown in Figure 2, the adoption of an Urbach tail with an exponential decay in $k_\lambda$ fails to reproduce the observed trends in the $k$-$w$ data. An Urbach tail represents different physics to our model. An Urbach tail intends to model disorder (e.g. defects, thermal effects) that results in localized states that extend into the forbidden region of the optical gap. Our model considers that the optical gap itself has a lognormal distribution. This distribution is implicit in the complex, non-crystalline nature of natural LAC, which is likely to contain π-conjugated domains spanning a broad range of energy gaps. Unlike the Urbach tail, which relies on the two-step assumption of first treating LAC as defect-free and then introducing defects through the tail, modelling a distribution of optical gaps captures a physical reality where variation across π-conjugated domain sizes is expected to influence absorption more strongly than small intradomain defects. Finally, our model results in a spectral absorption function that is smooth, which is an established issue with the Urbach tail [20], while using fewer model parameters.

Rather than a distribution of $\lambda_g$, it is also possible to derive a simple two-component variant of the Tauc model, explicitly mixing black carbon (BC) with a single type of BrC (see the Supplementary D). Aerosol aethalometer data is often interpreted using an analogous approach e.g., [39]. These models also result in absorption tails, with the black carbon absorbing across the domain and the BrC resulting in a sharp increase in the absorption at shorter wavelengths. However, like an Urbach tail, such a model also results in $k$-$w$ curves that are discontinuous (when the BrC stops contributing to the absorption) and do not reproduce single component $k$-$w$ data, as in Figure 2. Nevertheless, such a model gives some intuition as to what happens when one encounters mixtures in the atmosphere, where $k$-$w$ pairs appear below the curves shown in Figure 2. Such a model can and should be extended to incorporate mixtures of BC with BrC while adhering to the extended model using a distribution of $\lambda_g$.

The $k$-$w$ data and associated trends have been shown in multiple forms. Figure 3 reframes the data on a $\ln k$-$w$ axis, consistent with the presentation of Saleh [17] and adding the corresponding categories from that work (e.g., S-BrC). The current model roughly follows the existing categories but uses a central estimate and band rather than discrete categories. Isolines of constant optical gap are poorly aligned with these boxes, suggesting that an update to these categories may be due. The existing categories are roughly aligned with optical gap wavelengths, $\lambda_g$, of 400 nm (VW-BrC), 550 nm (W-BrC), and 750 nm (M-BrC), and 850 nm (S-BrC) and $\sigma_g = 1.5$, consistent with the char continuum. For the soot continuum, the existing categories do not describe the data accurately. Other prior parameterizations are compared with this work in Supplementary Figure F2. Note that most of these empirical expressions do not reproduce the broader literature. Further, given the empirical nature of the expression from Saleh, et al. [18], those expressions fail to predict newer data from Cheng, et al. [25] that were collected on a similar experimental setup to the former study.

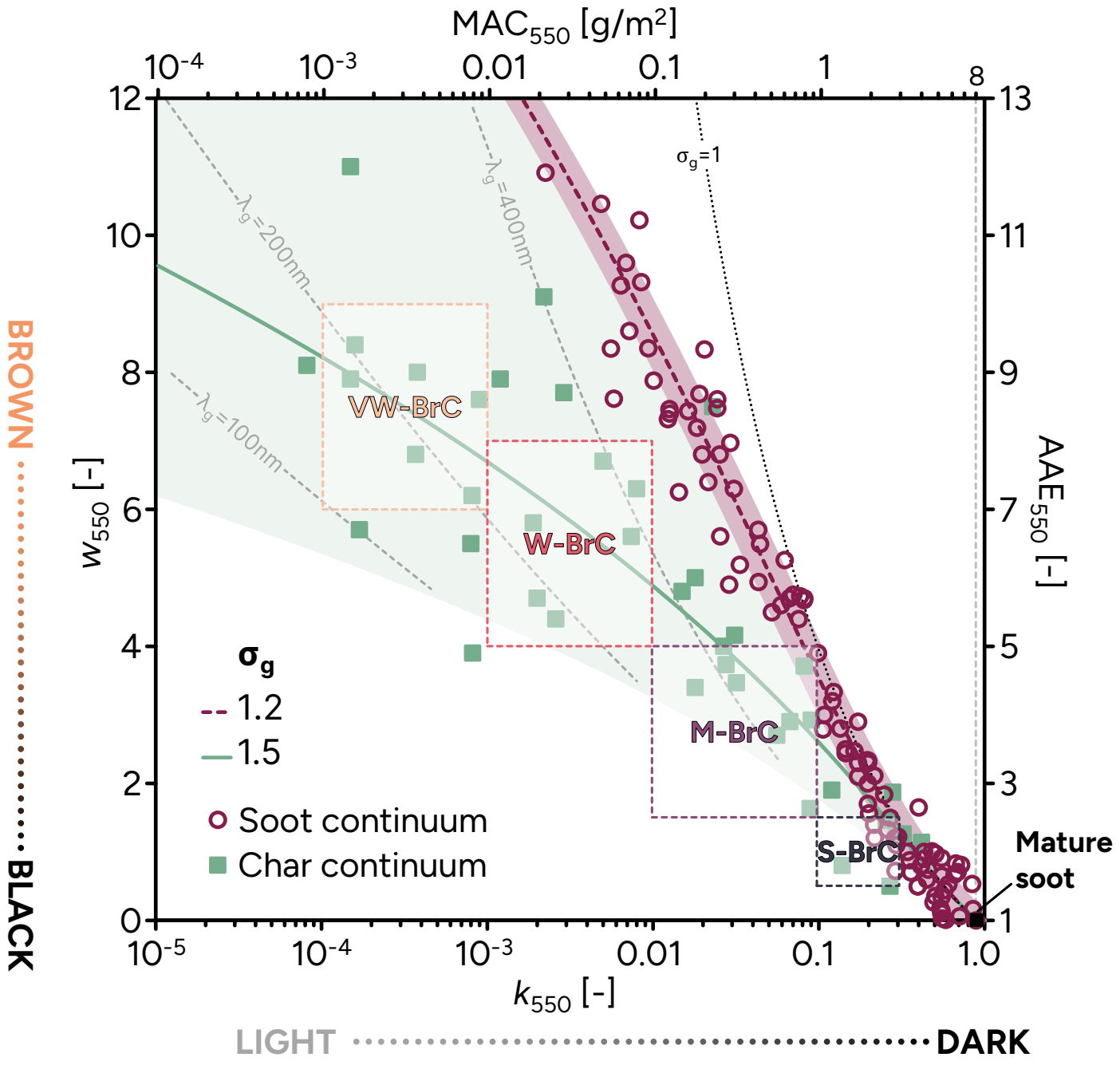

**Figure 3. Comparison with prior categories of atmospheric brown carbon.** Imaginary refractive index, $k_{550}$, versus its wavelength dependence, $w_{550}$, for the same data as Figure 2 but on a log-linear scale, matching Saleh [17] and also showing the particle categories from Saleh [17]. The MAC and AAE axes correspond to a wavelength of $\lambda = 550$ nm and RDG-FA combined with $n = 1.6$, $H = 1.1$, and $\rho = 1.8$ g/cm$^3$. Model curves and shading are identical to that in Figure 2. Light, dashed lines indicate isolines of harmonic mean optical gap wavelength.

The model provides qualitative support for the trend in AAE as a function of the optical gap observed by Minutolo, et al. [12], correctly anchoring the AAE to 1 when $E_g = 0$ rather than representing a linear trend. A quantitative analysis was not possible, given that extinction is reported without an explicit scattering correction.

### Potential applications

Immediately, the literature compilation provides strong evidence for the validity of Tauc theory for a significant subset of carbonaceous particles across the visible spectrum. This would encourage the interpretation of absorption data with $\lambda_g$ and $\sigma_g$. We note that there is some degree of correlation between these properties, where changes in one quantity can be partially offset by the other quantity to provide a similar absorption spectrum. This requires care in terms of uncertainty quantification.

The theory can be applied to sample characterization and the inference of sample properties. Light absorption spectra – whether represented by $k_\lambda$, $MAC_\lambda$, or $E(\mathbf{m}_\lambda)$ – is somewhat universal, as per Figure 1. As such, the shape can, in theory, provide the absolute scaling of the absorption without an estimate of mass concentration. For example, in-flame absorption measurements of soot at multiple wavelengths could yield the absolute scale of $E(\mathbf{m}_\lambda)$ throughout a flame, without a simultaneous, and often challenging, independent measurement of volume fraction or mass concentration. The theory could also be used to translate the optical properties between wavelengths.

In ambient samples, the wavelength dependence of light absorption, $w_\lambda$, can be measured without knowing the mass of absorbing species, which would be required to obtain an absolute $k_\lambda$. In such scenarios, it may be informative to estimate $w_\lambda$ from spectral data, before estimating $k_\lambda$ from $w_\lambda$ with the present model. For example, in the Garver-Siegel Maritorena (GSM) semi-analytical ocean-colour inversion framework for satellite applications, a spectral decay slope equivalent to $w_\lambda$ is assumed as a global constant to reduce the degrees of freedom in the inversion [40]. Our model could be used to allow spectral decay to vary, without introducing an additional degree of freedom. The mass concentration of LAC could then be retrieved by $\beta_{\mathrm{abs}} = M \cdot \mathrm{MAC}_\lambda$.

Sample properties will affect many such measurements. In UV/vis extinction spectroscopy, light scattering may bias the absorption inferred for colloidal samples [41]. In both aerosols and colloids, Mie effects in spherical particles that are large relative to $\lambda$ can enhance or suppress absorption per unit mass, depending on particle size and $k_\lambda$ [42]. Large aspherical particles will respond in even more complex ways. Particles wherein one type of LAC material is mixed with another material (known as internal mixing in aerosol science) will introduce further real-world complexity. However, mixtures have trajectories that are distinct from those discussed herein. As a result, the described theory could be applied to distinguish internally mixed aerosols from homogeneous ones, with caveats surrounding uncertainties in the char continuum values. For example, absorption enhancement by organic coatings on soot will result in $k$-$w$ pairs above the modeled curves in Figure 2. In contrast, binary mixtures of particles along the continuum will shift $k$-$w$ pairs down below the model curves (e.g., as in Figure D1 in the supplement).

Choosing discrete regions along these curves could mimic the categories proposed by Saleh [17] for improved representation of these materials in climate models, as shown in Figure 3. Meanwhile, the bands and broader uncertainties could be used to estimate uncertainties in climate models. These uncertainties may be substantially smaller than the shaded regions around the $\sigma_{\mathrm{g}} = 1.5$ ($\pm$ 25 %) line in Figure 2 once weighted by the ground-level spectral irradiance shown in Figure 1.

When aerosol particles shift from dark, strongly absorbing black carbon (BC) toward lighter, less absorbing brown carbon (BrC), $\lambda_{\mathrm{g}}$ decreases and their ability to absorb sunlight drops. Figure 4b shows the corresponding solar-spectrum weighted MAC and the change in the simple forcing efficiency (SFE) relative to the non-absorbing case, i.e., MAC = 0. In both cases, we use the ASTM G173-03 Reference Spectra and the default global values provided by Chen and Bond [43], as described in Supplementary H. The SFE is a measure of direct warming per unit aerosol mass, which requires assumptions about the aerosol phase (fraction of solar radiation backscattered by an aerosol and mass scattering coefficient) that may depend strongly on non-absorbing organics and sulphates that are beyond the scope of the present discussion. The solar-weighted MAC avoids some of these assumptions.

The same quantities can be equally used to state how much BrC mass is required to obtain the same equivalent black carbon (eBC) measurement as mature soot (i.e., the same amount of absorption at a given measurement wavelength). One can roughly quantify this effect with an excess mass factor,

$$\gamma_\lambda = \frac{\mathrm{MAC}_{\mathrm{soot},\lambda}}{\mathrm{MAC}_\lambda}, \tag{4}$$

where $\mathrm{MAC}_{\mathrm{soot},\lambda}$ is the relative light absorption of mature soot at a given wavelength, and $\mathrm{MAC}_\lambda$ is the measured MAC at that same wavelength. We can predict $\mathrm{MAC}_\lambda$ with our model by converting $k_\lambda$ to $\mathrm{MAC}_\lambda$. For example, when $\sigma_{\mathrm{g}} = 0$,

$$\gamma_\lambda = \left( \frac{\lambda_{\mathrm{g}}}{\lambda_{\mathrm{g}} - \lambda} \right)^2 \cdot \frac{1}{\Theta\left( \lambda_{\mathrm{g}} - \lambda \right)}. \tag{5}$$

where $\Theta(\cdot)$ is the Heaviside function. One can also write an explicit expression for the extended model with a distribution of $\lambda_{\mathrm{g}}$, as shown in Supplementary I. Equation (5) can also be rephrased as a simple expression of $w_\lambda$,

$$\gamma_\lambda = \left( 1 + \frac{w_\lambda}{2} \right)^2. \tag{6}$$

As an example, Figure 4a shows that $\gamma_\lambda$ ~ 5 at $\lambda_g$ = 650 nm, indicating that one would need five times as much BrC to achieve the same amount of light absorption at $\lambda$ = 405 nm for particles having that $\lambda_g$ (as noted earlier, the grey dashed lines in Figure 3 visualize the connection between $\lambda_g$, $w$, and $k$). Any underestimation of the mass concentration has implications for human health and indirect climate effects (e.g., cloud interactions), as more particles are present than expected. A similar principle applies to interpreting elemental carbon (EC) measurements, though with different sensitivities [6]. The excess mass factor could also be used to correct the mass concentration, though it is subject to the amplification of measurement noise as the absorption approaches zero.

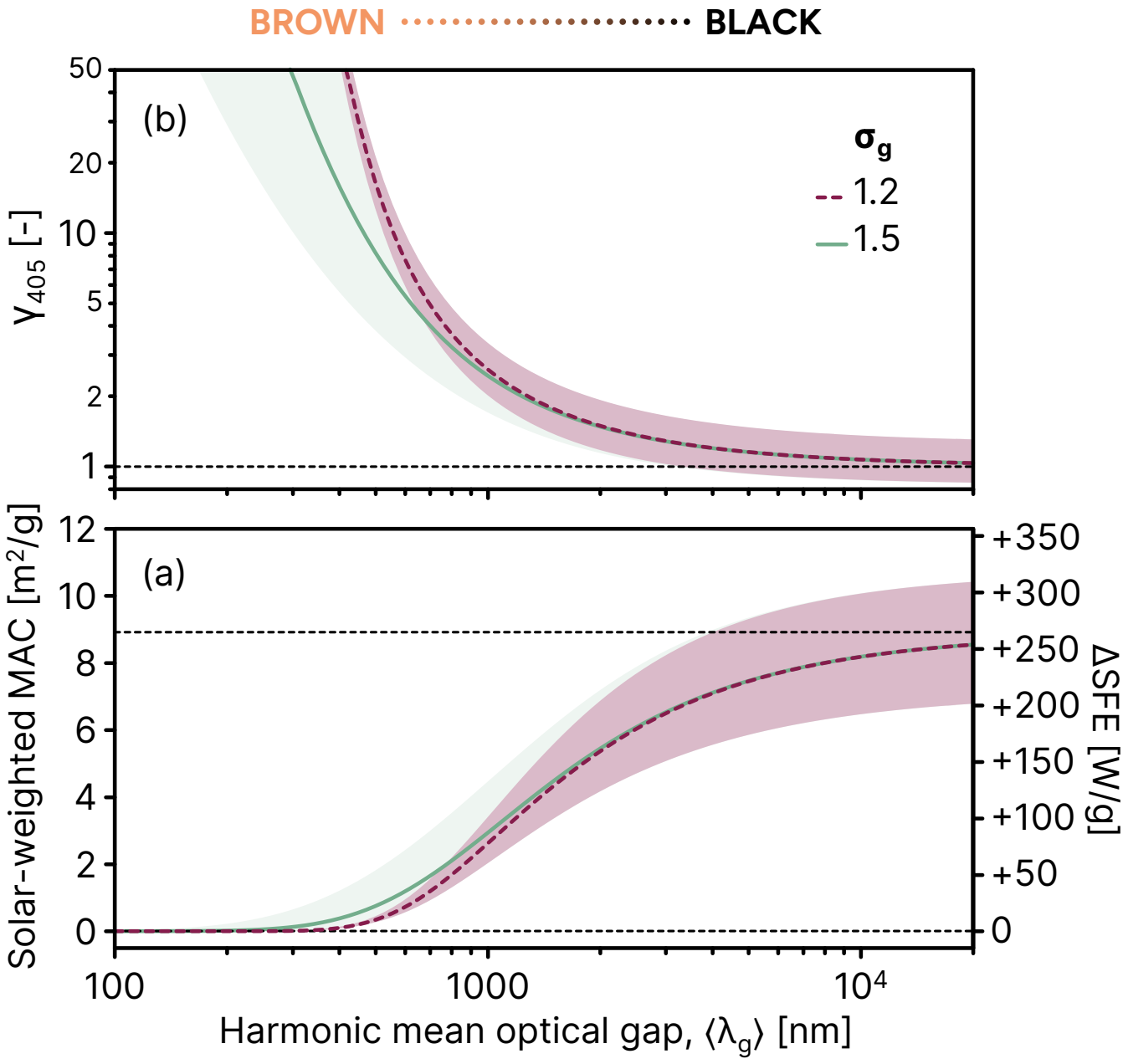

**Figure 4. Absorption contributions to simple forcing efficiency of BrC as a function of bandgap wavelength.** Bands correspond to uncertainties in $k_0$ (± 30 %) while spanning $\sigma_g$ = 1.2 to 1.9, akin to the shaded regions for the char continuum in other figures in this work. (b) Solar-weighted MAC is computed in the Rayleigh regime as a function of bandgap wavelength, $\lambda_g$. (a) The excess mass factor with the same *x*-axis, corresponding to the amount more mass of BrC that would yield the same absorption as mature BC. Note that the grey dashed lines in Figure 3 illustrated the connection between between $\lambda_g$, $w$, and $k$.

# Conclusions

This work has demonstrated that a modification of Tauc theory can describe both $k$-$w$ data and spectral absorption curves for light-absorbing carbon (LAC), encompassing many black and brown carbons in atmospheric, freshwater, and soil science. Further, the theory can be pinned to the well-known properties of mature soot. The results indicate that there are universal trends in the degree of π-conjugation or graphitization which underlie light absorption by many LAC.

Our model describes LAC light absorption with two parameters, the harmonic mean and geometric standard deviation (GSD) of the optical gap wavelength, while allowing for assessments of the extent of conjugation/graphitization of the LAC. For gas-to-particle materials (soot continuum), the GSD was $\sigma_{g,soot}$ = 1.2, while materials formed from carbonization of oxygen-rich precursors (char continuum), the GSD was $\sigma_{g,char}$ = 1.5 (± 25 %). The significantly larger standard deviation for the char continuum likely represents a broader variety in the molecular composition of those materials; the interpretation of this parameter deserves further study.

This model updates previous purely empirical expressions relating $k_\lambda$ and $w_\lambda$ in the literature e.g., [18] with a physical basis that explains why outliers to that trend in the $k$-$w$ domain can only occur through mixing heterogeneous materials. The model was shown to extrapolate to newer data [25], overcoming a weakness of existing empirical correlations. Notably, the lognormal distribution of $\lambda_g$ in our model results in a spread of properties that precludes the need for the empirical Urbach tail proposed by previous work to explain the slow decay of absorption at large $\lambda$. Our model describes this observed decay using a mathematically smooth formulation, which can be meaningfully translated to the $k$-$w$ domain without introducing cusps and unrealistic trends. Future work might extend this model by accounting for both externally and internally mixed aerosols and developing retrieval or categorization schemes for mixtures of different LAC types.

# Methods

## Extending the Tauc model to the $k$-$w$ domain

In the Tauc model, the absorption coefficient, $\alpha$, is commonly given by [11,20],

$$\alpha = B^2 \left(E - E_{\mathrm{g}}\right)^2 / E \tag{7}$$

for $E > E_{\mathrm{g}}$, where $B$ is a material-specific Tauc constant, $E = hc/\lambda$ is the energy of the incident photons, $E_{\mathrm{g}} = hc/\lambda_{\mathrm{g}}$ is the optical gap energy, $\lambda$ is the wavelength, $\lambda_{\mathrm{g}}$ is optical band gap wavelength, $h$ is Planck’s constant, and $c$ is the speed of light in a vacuum. Here, we express both of these energies ($E$ and $E_{\mathrm{g}}$) as equivalent wavelengths rather than energy, which has the convenient feature of indicating the visible-light wavelength above which absorption is zero. In the small-particle limit [44], the imaginary component of the refractive index $k$ can be stated as

$$k_\lambda = k_0 \left(1 - \lambda/\lambda_{\mathrm{g}}\right)^2 \cdot \Theta\left(\lambda_{\mathrm{g}} - \lambda\right), \tag{8}$$

where $k_0 = B^2\hbar c/2$ and $\Theta(\cdot)$ denotes the Heaviside function, such that there is no absorption in the optical gap, where $\lambda > \lambda_{\mathrm{g}}$. This expression is expected to remain valid in the visible and near-infrared; outside of that region, spectral features in the UV ($\lambda < \approx 350$ nm) or IR ($\lambda \gg 1000$ nm) may introduce substantial absorption features. Note that this form of the model lends itself to a simple non-dimensional representation, wherein $k/k_0$ and $\lambda/\lambda_{\mathrm{g}}$ collapse the model onto a single non-dimensional curve.

As noted in the introduction, the wavelength-dependence of $k$ has been widely modelled as a power-law slope based on empirical observations [15-18]:

$$w_\lambda \equiv -\frac{\partial \ln k_\lambda}{\partial \ln \lambda}. \tag{9}$$

Here, we explicitly frame this quantity in the context of the Tauc model. From Eq. (8),

$$w_\lambda = 2\frac{\lambda}{\lambda_{\mathrm{g}}}\left[\frac{1 - \lambda/\lambda_{\mathrm{g}}}{\left(1 - \lambda/\lambda_{\mathrm{g}}\right)^2}\right] = 2\left(\frac{\lambda}{\lambda_{\mathrm{g}} - \lambda}\right). \tag{10}$$

The former version will be useful following generalization later in this work. The latter form again resembles expressions provided for the AAE previously [11,20] but is phrased in terms of the morphologically-independent wavelength dependence of $k$ rather than the AAE. Rearranging, one can now state

$$\lambda_{\mathrm{g}} = \lambda\left(\frac{2 + w_\lambda}{w_\lambda}\right), \tag{11}$$

which allows seamless conversion between $w_\lambda$ and $\lambda_g$. Substituting Eq. (11) into Eq. (8) yields a simple relationship between $k_\lambda$ and $w_\lambda$:

$$k_\lambda = k_0 \left( \frac{2}{2 + w_\lambda} \right)^2 . \tag{12}$$

Recalling that $k_0 = B^2 \hbar c/2$, we observe that for any set of materials sharing a common material constant $B$, these expression collapse $k$-$w$ data onto a single curve. If $k$-$w$ data are first log-transformed, then the slope of this curve is expected to be –2:

$$\ln k_\lambda = \ln(4k_0) - 2\ln(2 + w_\lambda) . \tag{13}$$

The slope of $w_\lambda$ in terms of $k_\lambda$ would be the reciprocal, –1/2, which is observed in various figures in this work. We also note that normalizing $k_\lambda$ to $k_0$ and $\lambda$ to $\lambda_g$ collapses absorption spectra onto a single curve.

## Anchoring the Tauc parameter ($B$ or $k_0$) to a known material

In Eq. (12), a single unknown connects $k$ with $w$: $k_0 = B^2 \hbar c/2$. In 2D materials like graphite, the quadratic form of Tauc theory is a reasonable approximation resulting from a distribution of Gaussian density of states [45-47] rather than from an explicit square-root density of states as in Tauc’s original theory [48]. Consequently, the constant in Tauc’s equation, $B$, could take on a slightly different physical meaning. Thus, here we consider a single value of $B$ or $k_0$ as representative of the scaling of this approximation rather than purely as a material constant. Then, a single reference point on the curve will fully constrain the expression. Mathematically, the simplest choice of reference is the limit where $w_\lambda = 0$, such that Eq. (12) simplifies to

$$k_\lambda = k_0 . \tag{14}$$

Conveniently, this reference point also corresponds to very high values of $k$, such that the uncertainties in the absorption measurement should be lowest. For carbon aerosols, this point corresponds to mature soot, a well-characterized material with $\mathrm{MAC}_{\mathrm{soot},550} = 8\ \mathrm{m}^2/\mathrm{g}$ at $\lambda = 550$ nm [37]. Soot is a fractal aggregate of highly graphitized spherules, whose MAC can be expressed as a function of $k_\lambda$ using Rayleigh-Debye-Gans theory for fractal aggregates (RDG-FA theory):

$$\mathrm{MAC}_\lambda = H \frac{4\pi\zeta_\lambda}{\lambda\rho} k_\lambda . \tag{15}$$

where $H$ is a correction factor for RDG-FA derived from exact numerical methods [37,49]; and $\zeta$ accommodates the real refractive index as [11],

$$\zeta_\lambda \equiv \frac{9n_\lambda}{\left(n_\lambda^2 - k_\lambda^2 + 2\right)^2 + 4n_\lambda^2 k_\lambda^2} . \tag{16}$$

By extension,

$$k_\lambda = \frac{\lambda\rho}{4\pi H} \frac{1}{\zeta(k_\lambda)} \mathrm{MAC}_\lambda \tag{17}$$

which can be solved for $k$ using an iterative solver, given the dependence of $\zeta$ on $k$.

Now, for mature soot,

$$k_0 = \frac{\lambda \rho_{\text{soot}}}{4\pi H} \frac{1}{\zeta_{\text{soot}}\left(k_0\right)} \text{MAC}_{\text{soot},\lambda}, \tag{18}$$

where $\rho_{\text{soot}}$ is the material density of soot, $\zeta_{\text{soot}}$ incorporates the real refractive index of soot, and $\text{MAC}_{\text{soot},\lambda}$ is the MAC of soot at the chosen wavelength. Using mean values for the physical properties for soot ($\rho_{\text{soot}} = 1.8$ $\text{g/cm}^3$; $H = 1.05$, $n = 1.65$, $\lambda = 550$ nm, $\text{MAC}_{\text{soot},550} = 8.0 \pm 0.7$ $\text{m}^2/\text{g}$) we obtain $k_0 = 0.89$. This value of $H$ represents a rough average value modeled by Sorensen, et al. [49]. A range of possible values of $k_0$ can be calculated for cases where $H \in [1.05, 1.15]$, $n \in [1.65, 1.55]$, and $\rho \in [1.65, 1.9]$ are $k_0 \in [0.69, 1.15]$. These values of $k_0$ are directly comparable with the complex refractive indices of soot retrieved in previous work: $1.55 + i0.86$ [21], $1.66 + i0.76$ [50], and $1.95 + i0.79$ and $1.75 + i0.63$ [51]. It is important to recognize that $n$ and $k$ covary in such retrievals. Thus, our $k_0$ of 0.89 should be compared with the 0.86 reported by Bescond, et al. [21], as we have assumed $n = 1.6$ for consistency with the $n$ reported for water- and methanol-soluble brown carbon [16] and atmospheric organic carbon in general [52,53]. We emphasize that we have not assumed a constant $\rho$ in this treatment; $\rho_{\text{soot}}$ is only used to calculate $k_0$. Potential variability in $k_0$ is included as an uncertainty range in the plots later in this work. We used $k_0 = 0.89$ (± 30 %) in our analyses, which roughly covers both uncertainties due to physical properties of the materials and the range of $k$ from the literature.

While $k_0$ was derived from the well-known properties of soot, it is also possible to estimate $k_0$ from previously reported Tauc parameters for atmospheric brown carbon, humic acid extracts, and amorphous carbon films (see Supplementary Table E1). The resulting values of $k_0$ are within a factor of 2 of $k_0 = 0.89$. While the range is large, this still seems rather remarkable, given the wide range of materials, considerable uncertainties in the material properties (e.g., density), and the fact that $\sigma_g$ was not considered for these estimations.

### Extension to a distribution of $\lambda_g$

It would be reasonable to expect natural LAC to contain a range of materials with a range of optical energy-gap wavelengths $\lambda_g$. This may be viewed as representing a range of $\pi$-conjugated molecular structures for chromophores or graphitic and graphene domain sizes for carbonized materials [54-56]. We therefore take a lognormal distribution as the simplest and most appropriate representation of intrinsic variability in $\lambda_g$ and analytically convolved a lognormal distribution with the simpler one-parameter model, Eq. (12). The result is a closed form expression for $k_\lambda$ that incorporates the harmonic mean of $\lambda_g$, $\langle\lambda_g\rangle$, and a geometric standard deviation, $\sigma_g$, that controls an absorption tail:

$$k_\lambda = k_0 \Phi\left(\zeta_0\right) \left[ 1 - 2R_1 \left( \lambda / \langle \lambda_g \rangle \right) + M_{-1}^2 R_2 \left( \lambda / \langle \lambda_g \rangle \right)^2 \right], \tag{19}$$

where $\Phi(\zeta_0)$, $R_1$, $R_2$, and $M_{-1}$ are functions of $\lambda/\langle\lambda_g\rangle$. Here, $\Phi(\zeta_0)$ replaces the Heaviside function, offering a softer cutoff for the absorption when $\lambda < \lambda_g$. Similarly, one can define a function for the wavelength-dependence of the absorption,

$$w_\lambda = 2 \frac{\lambda}{\langle \lambda_g \rangle} \left[ \frac{R_1 - M_{-1}^2 R_2 \left( \lambda / \langle \lambda_g \rangle \right)}{1 - 2R_1 \left( \lambda / \langle \lambda_g \rangle \right) + M_{-1}^2 R_2 \left( \lambda / \langle \lambda_g \rangle \right)^2} \right]. \tag{20}$$

Full details on this expression and the corresponding analytical form for $w_\lambda$ are provided in Supplementary A.

## Author Contributions

T.A.S – Conceptualization (model conception, derivation, and validation), Formal Analysis, Investigation, Methodology, Funding Acquisition, Writing – original draft, Writing – review and editing; R.M. – Investigation; J.C.C – Supervision, Conceptualization (interpretation), Funding Acquisition, Writing – review and editing.

## Acknowledgements

This work was funded by the Government of Canada, including the Small Teams Initiative at the National Research Council Canada. The authors would also like to acknowledge useful comments from Zhancong (Zac) Liang and Alireza Moallemi.

## Data availability

Compiled data is made available in a CSV format and attached as Supplementary data files. Three files are included, one compiling $k$-$w$ and MAC-AAE data pairs from a wide range of sources and another two files with spectral absorption data from Heuser et al.[19] and from this work following the method of Corbin et al.[6].

## Code availability

Python code containing various utilities for evaluating the models in this work and converting between quantities has been made available at https://doi.org/10.5281/zenodo.25316278.

# Supplemental information for “Carbon naturally darkens as it browns”

## A. Methods: Extended model for lognormal distribution of $\lambda_g$

The simpler one-parameter model of Eq. (18) can be convolved with a lognormal distribution to represent a lognormal distribution of LAC materials:

$$k_\lambda = \int_{\ln\lambda}^{\infty} k_0 \left(1 - \lambda/\lambda_{\mathrm{g}}\right)^2 \cdot \phi\left[\frac{\ln\left(\lambda_{\mathrm{g}}/\overline{\lambda}_{\mathrm{g}}\right)}{\ln\sigma_{\mathrm{g}}}\right] \cdot \mathrm{d}\ln\lambda_{\mathrm{g}} \, , \tag{A1}$$

where the lower integral bound accounts for the fact that $\lambda_{\mathrm{g}} > \lambda$ in Tauc’s equation; $\phi(x)$ denotes the standard normal probability density function (pdf) with mean $\mu$ and standard deviation $\sigma$; $\overline{\lambda_{\mathrm{g}}}$ is the geometric mean $\lambda_{\mathrm{g}}$; and $\sigma_{\mathrm{g}}$ is a geometric standard deviation (GSD) representing the variability in $\lambda_{\mathrm{g}}$. Note that the Heaviside function is encoded in the integral limits. Unlike Pascual, et al. [56], this is considered a continuous distribution of $\lambda_{\mathrm{g}}$ rather than a discrete sum over aromatic rings. This is particularly reasonable for larger graphitic domains but likely remains valid to smaller sizes as the conjugated domains can be expanded depending on the attached functional groups, create a more continuous span of conjugated domain sizes in natural carbons. Carrying out the integration yields

$$k_\lambda = k_0 \Phi\left(\zeta_0\right)\left[1 - 2R_1\left(\lambda/\left\langle\lambda_{\mathrm{g}}\right\rangle\right) + M_{-1}^2 R_2 \left(\lambda/\left\langle\lambda_{\mathrm{g}}\right\rangle\right)^2\right], \tag{A2}$$

where

$$\Phi(x) = \frac{1}{2}\left[1 - \mathrm{erf}\left(\frac{x}{\sqrt{2}}\right)\right] \tag{A3}$$

is the complementary cumulative distribution function of a standard normal distribution, which intrinsically accounts for the effect of the lower integral bound in Eq. (A1);

$$\zeta_n = \frac{\ln\left(\lambda/\left\langle\lambda_{\mathrm{g}}\right\rangle\right) - \left(n + 1/2\right)\left(\ln\sigma_{\mathrm{g}}\right)^2}{\ln\sigma_{\mathrm{g}}} \tag{A4}$$

indicates the relative position of the wavelength to the mean gap wavelength modified by a factor $n$;

$$R_n = \Phi\left(\zeta_n\right)/\Phi\left(\zeta_0\right) \tag{A5}$$

is the ratio of complementary error functions;

$$M_{-1} = \exp\left[\frac{1}{2}\left(\ln\sigma_{\mathrm{g}}\right)^2\right] \tag{A6}$$

is a factor related to the first negative moment of the lognormal distribution; and

$$\left\langle\lambda_{\mathrm{g}}\right\rangle = \tilde{\lambda}_{\mathrm{g}}/M_{-1} \, , \tag{A7}$$

is the harmonic mean of $\lambda_g$. In this expression, the $\Phi(\zeta_0)$ contribution acts to weight the curves with different $\lambda_g$, cutting off the higher $\lambda_g$ contributions. The square bracket term corrects for the shape of those terms that are included. The use of a harmonic mean simplifies some of the terms and correctly accommodates the tail without reducing the absorption outside of the tail. This expression has a similar form to that for Tauc ($\sigma_g = 1.0$) but features an incomplete square that cannot immediately be simplified except when $\sigma_g = 1$. This feature stems from the fact that the absorption tail features truncated terms that introduce the $\Phi(x)$ contributions that do not simplify. While one cannot directly solve for $\langle\lambda_g\rangle$, this function is monotonic and so provides a direct map between $\langle\lambda_g\rangle$ and $k$ that can be solved for numerically.

One can also compute a closed form derivative corresponding to $w_\lambda$,

$$w_\lambda = 2\frac{\lambda}{\langle\lambda_g\rangle}\left[\frac{R_1 - M_{-1}^2 R_2\left(\lambda/\langle\lambda_g\rangle\right)}{1 - 2R_1\left(\lambda/\langle\lambda_g\rangle\right) + M_{-1}^2 R_2\left(\lambda/\langle\lambda_g\rangle\right)^2}\right], \tag{A8}$$

This form is comparable to Eq. (10) but with incomplete squares stemming from the use of a lognormal distribution of $\lambda_g$.

Mapping $k$ to $w$ and vice versa again requires numerical solvers, with a typical workflow involving calculating $\langle\lambda_g\rangle$ using numerical root finding before direct evaluation of Eq. (A2) or Eq. (C8) to obtain $k$ or $w$ respectively. Across all of these equations, assuming $\sigma_g = 1$ or a single optical gap, yields $M_{-1} = 1$, $R_1 = R_2 = 1$, and a simplification of the model to the reformulated Tauc model, equal to Eq. (10), as expected.

# B. Methods: MAC variant of the model

It is also possible to phrase the extended model incorporating a lognormal distribution as a function of MAC. To do so, it is simplest to approximate $\zeta$ as a constant (e.g., $\zeta \sim 0.65$), given it is a weak function of $k$ and as suggested by Sun, et al. [11]. In this case, using RDG-FA yields:

$$\mathrm{MAC}_\lambda = \frac{4\pi\zeta H}{\lambda\rho} k_\lambda . \tag{B1}$$

Substituting the expression for $k_\lambda$,

$$\mathrm{MAC}_\lambda = \frac{4\pi\zeta H k_0}{\rho}\frac{1}{\lambda}\left(1 - \frac{\lambda}{\lambda_g}\right)^2 \cdot \Theta\left(\lambda_g - \lambda\right). \tag{B2}$$

Grouping the pre-factor contributions into a new pre-factor,

$$\mathrm{MAC}_\lambda = C\frac{1}{\lambda}\left(1 - \frac{\lambda}{\lambda_g}\right)^2 \cdot \Theta\left(\lambda_g - \lambda\right). \tag{B3}$$

Here, $C = 4.40$ $cm^3/g$ when $\zeta = 0.65$, $H = 1.1$, $k_0 = 0.89$, and $\rho = 1.8$ $g/cm^3$. Alternatively, one can add a reference wavelength to state

$$\mathrm{MAC}_\lambda = \mathrm{MAC}_{\mathrm{soot},\lambda_{\mathrm{ref}}}\left(\frac{\lambda_{\mathrm{ref}}}{\lambda}\right)\left(1 - \frac{\lambda}{\lambda_g}\right)^2 \cdot \Theta\left(\lambda_g - \lambda\right). \tag{B4}$$

where $\mathrm{MAC}_{\mathrm{soot},\lambda\mathrm{ref}} = C/\lambda_{\mathrm{ref}}$. Using $\lambda_{\mathrm{ref}}$ = 550 nm, $\mathrm{MAC}_{\mathrm{soot},\lambda\mathrm{ref}}$ = 8.0 $\mathrm{g/m^2}$, as expected. This allows for direct fitting to MAC data retrieved from measurements. This model can easily be extended to incorporate distribution of $\lambda_g$, substituting the latter term in Eq. (B4) for that in Eq. (A2),

$$\mathrm{MAC}_{\lambda} = \mathrm{MAC}_{\mathrm{soot},\lambda_{\mathrm{ref}}} \Phi(\zeta_0) \left[ 1 - 2R_1 \left( \lambda / \langle \lambda_{\mathrm{g}} \rangle \right) + M_{-1}^2 R_2 \left( \lambda / \langle \lambda_{\mathrm{g}} \rangle \right)^2 \right]. \tag{B5}$$

Note that the $1/\lambda$ term contributes more to the spectral changes through the visible wavelength range than the $(1 - \lambda/\lambda_g)^2$ term for $\lambda_g > 2.5$ μm, which may apply to some types of atmospheric carbon. This qualitatively supports observations by Asmi, et al. [57], where the assumption of AAE = 1 surprisingly resolved much of the trends observed as a function of wavelength.

Such a model can also be phrased in terms of an absorption coefficient,

$$\begin{aligned} \beta_{\mathrm{abs}} &= M \cdot \mathrm{MAC}_{\lambda} \\ &= M \cdot \mathrm{MAC}_{\mathrm{soot},\lambda_{\mathrm{ref}}} \left( \frac{\lambda_{\mathrm{ref}}}{\lambda} \right) \left( 1 - \frac{\lambda}{\lambda_{\mathrm{g}}} \right)^2 \cdot \Theta \left( \lambda_{\mathrm{g}} - \lambda \right) \end{aligned}. \tag{B6}$$

where $M$ is the mass concentration of aerosol. As before, the model can be extended to account for a distribution of $\lambda_g$,

$$\beta_{\mathrm{abs}} = M \cdot \mathrm{MAC}_{\mathrm{soot},\lambda_{\mathrm{ref}}} \cdot \Phi(\zeta_0) \left[ 1 - 2R_1 \left( \lambda / \langle \lambda_{\mathrm{g}} \rangle \right) + M_{-1}^2 R_2 \left( \lambda / \langle \lambda_{\mathrm{g}} \rangle \right)^2 \right]. \tag{B7}$$

Given that $\mathrm{MAC}_{\mathrm{soot},\lambda\mathrm{ref}}$ is constrained, the only remaining unknowns are $M$, $\lambda_g$, and $\sigma_g$, allowing one to obtain an estimate of mass concentration. Uncertainty in this mass concentration is significant, but it avoids the explicit need to measure an independent mass concentration.

# C. Methods: Continuously differentiable Tauc-Urbach model

As noted previously, the Tauc model defines the absorption as

$$\alpha = \frac{B^2 \left( E - E_{\mathrm{g}} \right)^2}{E}. \tag{C1}$$

The Urbach model attaches a tail, where beyond a certain cut energy or wavelength, the absorption is determined by

$$\alpha = \alpha_{\mathrm{U}} \exp \left( \frac{E - E_0}{E_{\mathrm{U}}} \right). \tag{C2}$$

There are three parameters in this function: the pre-factor, $\alpha_U$; Urbach energy, $E_U$; and the reference energy $E_0$. The Urbach energy is typically selected based on the material, leaving two free parameters. The absorption should be continuous at some transition energy at which the Urbach tail begins, by construction. Assigning this transition to $E_0$,

$$\alpha_{\mathrm{U}} = \alpha_0 \frac{B^2 \left( E_0 - E_{\mathrm{g}} \right)^2}{E_0} \tag{C3}$$

and

$$\alpha = \alpha_0 \frac{B^2 \left(E_0 - E_\mathrm{g}\right)^2}{E_0} \exp\left(\frac{E - E_0}{E_\mathrm{U}}\right). \tag{C4}$$

Here, we consider a variant of this model that adds the condition that the function also be continuously differentiable in log-log space, such that the AAE will also be continuous at the transition energy, $E_0$. The corresponding derivatives of the Urbach tail and Tauc equation are

$$\begin{aligned} \left.\frac{\partial \ln \alpha}{\partial \ln E}\right|_{E=E_0} &= \frac{\partial}{\partial \ln E}\left[\ln\left(\alpha_0 \frac{B^2 \left(E_0 - E_\mathrm{g}\right)^2}{E_0}\right) + \frac{E - E_0}{E_\mathrm{U}}\right] \\ &= E_0 / E_\mathrm{U} \end{aligned} \tag{C5}$$

and

$$\left.\frac{\partial \ln \alpha}{\partial \ln E}\right|_{E=E_0} = \frac{E_0 + E_\mathrm{g}}{E_0 - E_\mathrm{g}}, \tag{C6}$$

respectively. Setting these two expressions equal yields an explicit expression for the transition energy to allow for a continuous AAE

$$E_0 = \frac{1}{2}\left[E_\mathrm{g} + E_\mathrm{U} + \sqrt{E_\mathrm{U}^2 + E_g^2 + 6 E_\mathrm{g} E_\mathrm{U}}\right]. \tag{C7}$$

which depends on the optical gap. The equivalent form for $k$ in terms of $\lambda$ is a matter of some further algebra:

$$k = k_\mathrm{U} \frac{\lambda}{\lambda_0} \exp\left[\lambda_\mathrm{U}\left(\frac{1}{\lambda} - \frac{1}{\lambda_0}\right)\right]. \tag{C8}$$

where

$$k_\mathrm{U} = k_0 \left(1 - \lambda_0 / \lambda_\mathrm{g}\right)^2. \tag{C9}$$

and

$$\lambda_0 = \frac{1}{2}\left[\sqrt{\lambda_\mathrm{g}^2 + 6 \lambda_\mathrm{g} \lambda_\mathrm{U} + \lambda_\mathrm{U}^2} - \left(\lambda_\mathrm{g} + \lambda_\mathrm{U}\right)\right]. \tag{C10}$$

In the Urbach tail,

$$w = -\frac{\partial \ln k}{\partial \ln \lambda} = \frac{\lambda_\mathrm{U}}{\lambda} - 1, \tag{C11}$$

Note that this expression does not depend on the optical gap. Combining these expressions yields,

$$k = k_\mathrm{U} \frac{\lambda_\mathrm{U}}{\lambda_0} \exp\left(1 - \frac{\lambda_\mathrm{U}}{\lambda_0}\right) \cdot \frac{\exp(w)}{w + 1}. \tag{C12}$$

or

$$w = -\left\{1 + W_{-1}\left[-\frac{k_\mathrm{U} \lambda_\mathrm{U}}{k \lambda_0} \exp\left(-\frac{\lambda_\mathrm{U}}{\lambda_0}\right)\right]\right\}. \tag{C13}$$

where $W(x)$ is the Lambert-W function.

Overall, it is worth noting that this variant of the Urbach model is driven by convenience more than physics, beyond the fact that physics generally prefers a continuous function. The function is still not smooth, such that other derivatives beyond that chosen will remain discontinuous at this point. Thus, there are other options for merging the functions while maintaining continuity in one of the derivatives [58,59].

## D. Methods: Two-component BC-brC Tauc model

Whereas the main text considers a distribution of $\lambda_g$, it is equally feasible to perform calculations for binary mixtures (e.g., mature soot with brown carbon at a $\lambda_g$). In this case, the imaginary refractive index can be written as

$$k_\lambda = k_0 \left[ 1 - f_{\mathrm{BrC}} + f_{\mathrm{BrC}} \left( 1 - \lambda/\lambda_{\mathrm{g}} \right)^2 \cdot \Theta\left( \lambda_{\mathrm{g}} - \lambda \right) \right], \tag{D1}$$

where $H(x)$ is the Heaviside function and $f_{\mathrm{BrC}}$ is the fraction of brown carbon in the mixture (such that $f_{\mathrm{BrC}} = 0$ corresponds to black carbon), or

$$k_\lambda = \begin{cases} k_0 \left[ 1 - 2 f_{\mathrm{BrC}} \left( \lambda/\lambda_{\mathrm{g}} \right) + f_{\mathrm{BrC}} \left( \lambda/\lambda_{\mathrm{g}} \right)^2 \right] & \lambda < \lambda_{\mathrm{g}} \\ k_0 & \lambda \geq \lambda_{\mathrm{g}} \end{cases}. \tag{D2}$$

As elsewhere, we take the derivative,

$$w_\lambda = -\frac{\partial \ln k}{\partial \ln \lambda} = \begin{cases} 2 f_{\mathrm{BrC}} \dfrac{\lambda}{\lambda_{\mathrm{g}}} \left( \dfrac{1 - \lambda/\lambda_{\mathrm{g}}}{1 - 2 f_{\mathrm{BrC}} \left( \lambda/\lambda_{\mathrm{g}} \right) + f_{\mathrm{BrC}} \left( \lambda/\lambda_{\mathrm{g}} \right)^2} \right) & \lambda < \lambda_{\mathrm{g}} \\ 0 & \lambda \geq \lambda_{\mathrm{g}} \end{cases}, \tag{D3}$$

which is comparable to Eq. (10), but with an incomplete square in the denominator in a similar fashion to the Tauc model with a lognormal distribution of $\lambda_g$. This can be used to phrase $k$ in terms of $w$ and vice versa:

$$k_\lambda = k_0 \frac{2}{\left( w + 2 \right)^2} \left[ \left( w + 2 \right) \left( 1 - f_{\mathrm{BrC}} \right) + f_{\mathrm{BrC}} \pm \sqrt{f_{\mathrm{BrC}} \left[ f_{\mathrm{BrC}} - w \left( w + 2 \right) \left( 1 - f_{\mathrm{BrC}} \right) \right]} \right] \tag{D4}$$

and

$$w_\lambda = \frac{2 k_0}{k_\lambda} \left[ \sqrt{f_{\mathrm{BrC}} \left( \frac{k_\lambda}{k_0} - 1 + f_{\mathrm{BrC}} \right)} - \left( \frac{k_\lambda}{k_0} - 1 + f_{\mathrm{BrC}} \right) \right], \tag{D5}$$

where the positive root is used. One can also write expressions for $\lambda_g$ in terms of either quantity:

$$\frac{\lambda}{\lambda_{\mathrm{g}}} = 1 - \sqrt{\frac{\dfrac{k_\lambda}{k_0} - 1 + f_{\mathrm{BrC}}}{f_{\mathrm{BrC}}}} \tag{D6}$$

and

$$\frac{\lambda}{\lambda_{\mathrm{g}}} = \frac{1}{w_\lambda + 2} \left[ \left( w_\lambda + 1 \right) \pm \sqrt{\left( w_\lambda + 1 \right)^2 - \frac{w_\lambda \left( w_\lambda + 2 \right)}{f_{\mathrm{BrC}}}} \right], \tag{D7}$$

where either branch can be valid.

Figure D1 shows realizations of this model across different BrC fractions, with curves marking out different values of $\lambda_g$ at that fraction of BrC. Curves show similar shapes to those for an Urbach tail but are continuous, only featuring cusps when $w = 0$. The curves feature two roots where $w = 0$, corresponding to where the BrC is sufficiently mature to be BC and where the BrC does not contribute to the absorption because $\lambda > \lambda_g$. None of the curves match trends in the literature data. Nevertheless, the curves do show what happens when there are discrete mixtures of BC and BrC in real samples.

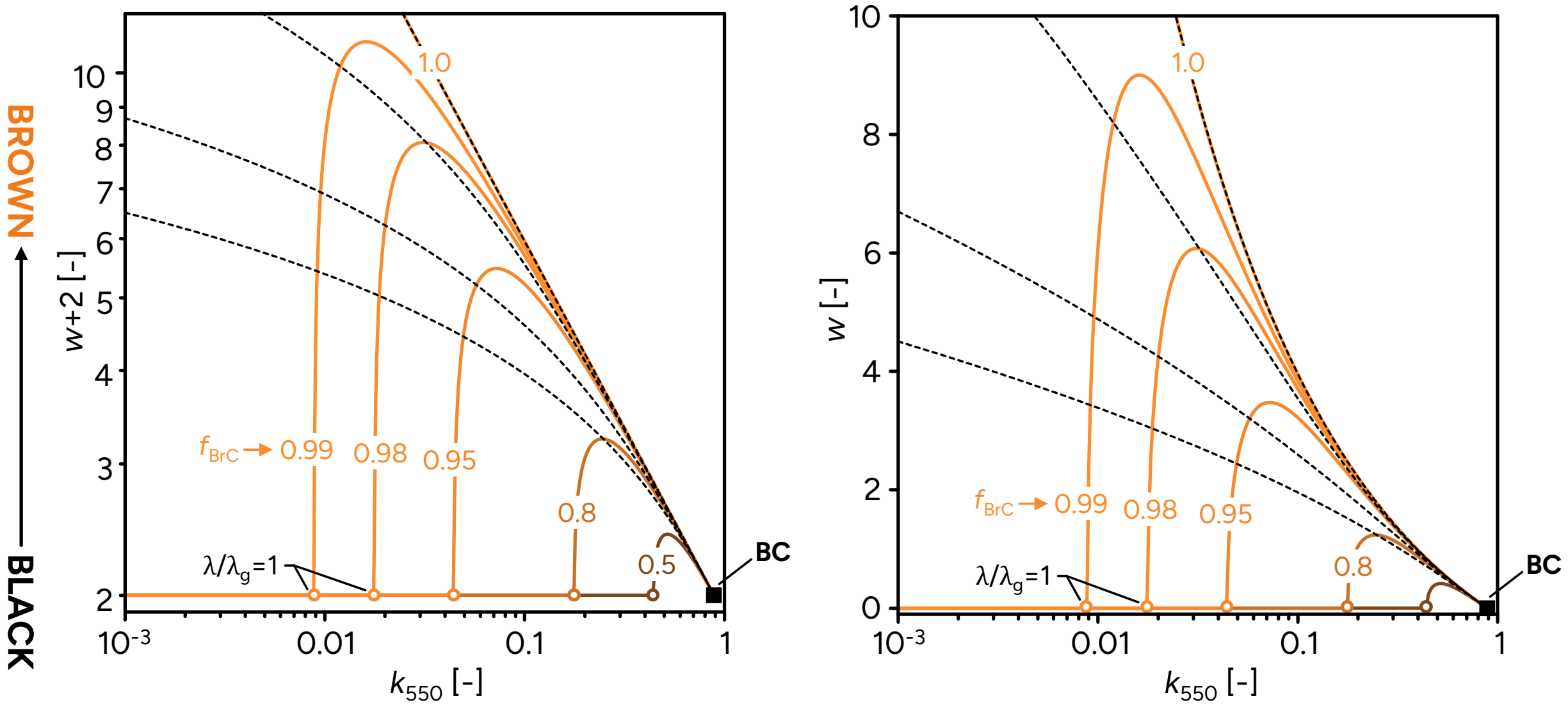

**Figure D1. Realizations of the two-component BC-BrC Tauc model (orange curves) at various fractions of brown carbon ($f_{BrC}$).** Black dashed lines correspond to the overdispersion model from the main text at $\sigma_g$ = [1, 1.2, 1.5, 1.9].

# E. Table of values for $k_0$ from the literature

**Table E1. Values for $MAC_{soot,550}$, $k_0$, and the $B$ as used in the literature and relevant to the expressions in this work.** Unless otherwise stated, the default assumed properties are $\rho = 1.8$ g/cm$^3$, $n = 1.6$, and $H = 1.1$.

| Study | Assumed properties | $MAC_{soot,550}$ [$m^2/g$] | $E(\mathbf{m_\lambda})_0$ | $\boldsymbol{k_0}$ | $B$ [$cm^{-1/2} \cdot eV^{-1/2}$] | $B$ [$cm \cdot g^{-1/2} \cdot eV^{-1/2}$] / $B^2$ [$cm^2 \cdot g^{-1} \cdot eV^{-1}$] |
| --- | --- | --- | --- | --- | --- | --- |
| Liu, et al. [37] | - | 8.0† | 0.38 | 0.89 | 300 | 223 / 49,900 |
| | $\rho = 1.9$ g/cm$^3$, $H = 1.05$, $n = 1.65$ | 8.35† (8 + 0.7/2) | 0.44 | 1.16 | 342 | 248 / 61,900 |
| | $\rho = 1.65$ g/cm$^3$, $H = 1.15$, $n = 1.55$ | 7.65† (8 − 0.7/2) | 0.32 | 0.69 | 264 | 205 / 42,300 |
| Bond and Bergstrom [51] | - | 7.5† | 0.36 | 0.82 | 288 | 214 / 46,200 |
| | $n = 1.75$<br>$H = 1$ | 4.7 | 0.25 | 0.63† | 253 | 188 / 35,500 |
| | $n = 1.95$<br>$H = 1$ | 4.8 | 0.25 | 0.79† | 283 | 210 / 44,500 |
| Sun, et al. [11] | - | 9.4 | 0.45 | 1.11 | 335 | 250† / 62,500 |
| Peuravuori and Pihlaja [60] fitted by Sun et al. (humic acid extracts) | $\rho = 1.5$ g/cm$^3$ | 4.9 | 0.20 | 0.43 | 208 | 170 / 28,900† |
| Limbeck, et al. [61] fitted by Sun et al. (water soluble OC) | - | 8.94 | 0.43 | 1.03 | 322 | 240 / 57,800† |
| Pascual, et al. [56] (amorphous carbon, 2 different samples) | - | 8.0 | 0.38 | 0.89 | 300 | 224 / 50,000† |
| | - | 10.7 | 0.51 | 1.59 | 402 | 300 / 90,000† |

†Indicates value in a given row from which other quantities are calculated.

# F. Results: Existing empirical expression relating *k* and *w*

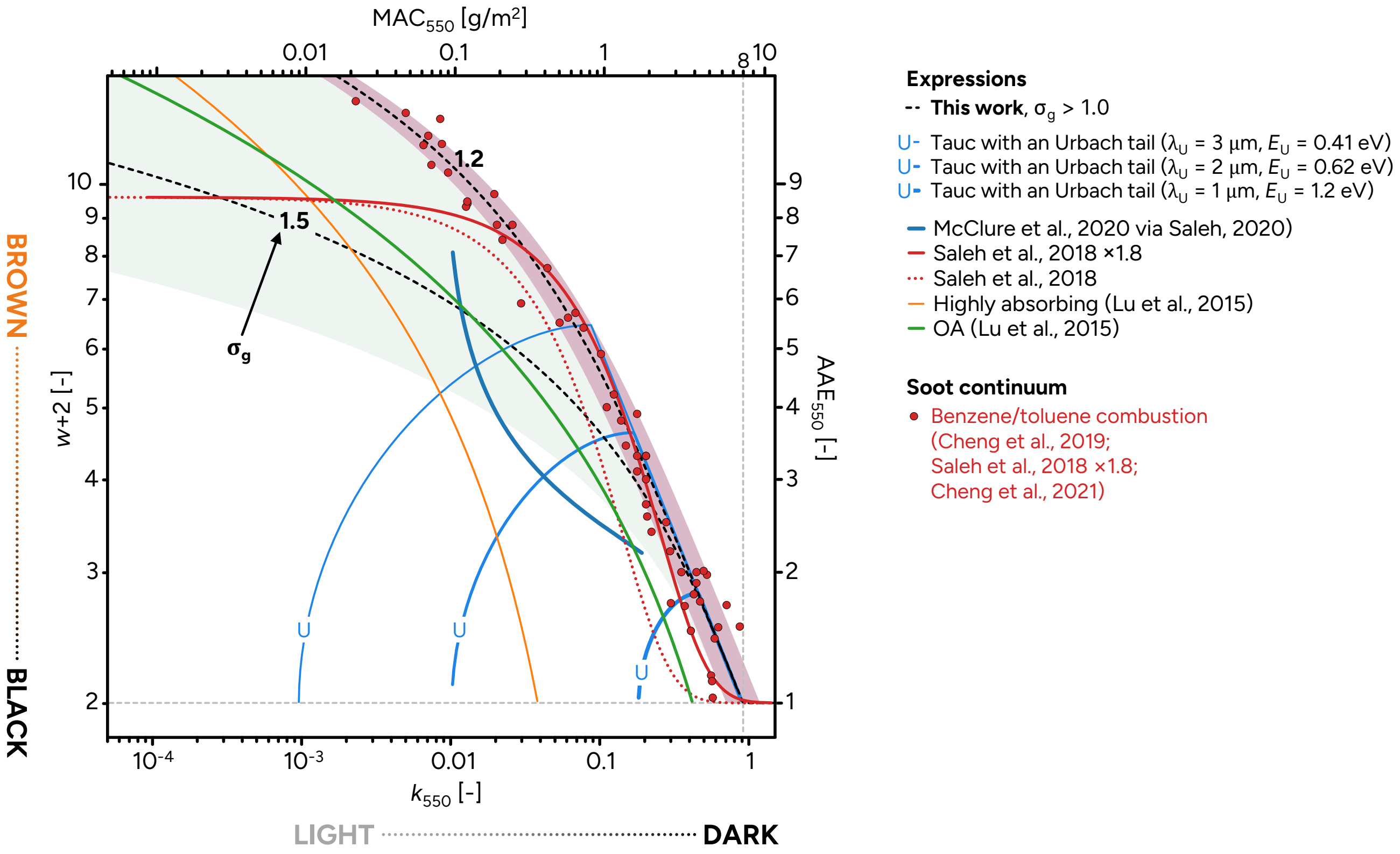

**Figure F2. Comparison of existing empirical expressions relating *k* and *w*.** Note that the Saleh et al. [18] expression fails to extrapolate to newer data from a similar experimental apparatus presented by Cheng, et al. [25]. That same expression is shifted by a factor of 1.8 to match data from Cheng, et al. [15], which was again collected from a similar experimental setup, as described in the main text. Also shown is a broader realization of the Urbach tails with different Urbach energies.

# G. Discussion: Model limitations

While broadly useful, the model presented in this work is not without its limitations of which the reader should be aware.

(1) When the graphitic domains are small, individual absorption peaks are expected to appear, attributed to individual molecules that make up the absorption at shorter wavelengths [11]. This model does not have a way by which to reproduce these peaks. However, two features likely limit the significance of this effect: (a) the absorption will be dominated by those particles with larger graphitic domains, where the individuals peaks have been smeared out, such that this theory is expected to apply, and (b) the absorption in these cases will be driven out of the visible region of the spectrum (e.g., benzene is colorless). Thus, these equations remain broadly useful for most of the broadband light-absorbing carbons relevant to climate and the wavelengths used in common instrumentation.

(2) The assumption of a constant $B$, which is used justify the anchoring of the expression to mature soot, may be violated for small graphitic domains due to quantum confinement. It has been noted that quantum confinement reaches a limit as the graphitic domain size increases, at which point the optical gap will continue to shrink while $B$ is expected to saturate. Extrapolating backwards from mature soot, which is expected to have the largest graphitic domains, one might then expect the value of $B$ for soot to apply across some range of maturity. The validation against experimental $k$-$w$ data generally supports a broader semi-empirical extension to much of the maturity continuum. Broader applicability may be because Tauc theory is not strictly obeyed for 2D materials like the graphitic domains here, which instead relies on a base distribution of graphitic domains to give a Tauc-like behavior. Thus, $B$ may instead be related to the base (prior to overdispersion) distribution of $sp^2$ domain sizes [45], which may vary less over the maturity spectrum. Nevertheless, there is also expected to be some natural variability in the value of $B$, e.g., evidenced by the slopes of Tauc plots of absorption from soot of differing maturities [62]. This undoubtedly contributes to some of the scatter observed in the $k$-$w$ data that may prove difficult to remove with further study.

(3) The assumption of a constant $n = 1.6$ across the entire continua will contain considerable uncertainties, with the largest uncertainties for less mature particles. This would almost certainly contribute to the scatter observed in the data for the char and soluble BrC continuum.

(4) Similarly, density is also expected to vary across the spectrum. The precise influence of these variations depends on how the measurements were made and interpreted. The refractive index is a fundamental property, such that density could be understood to only impact the conversion of refractive indices to MAC in practice. The minutia of this issue will be hard to entirely disentangle but does not seem to significantly impact the trends observed for soot, where density changes are known to exist [63-65].

(5) This model does not contend with coated soot and the corresponding lensing effects [66-68], which represents a distinct category of light-absorbing carbon.

(6) The model also does not directly address discrete mixtures of mature soot with brown carbon (e.g., soot and nanochar). However, the latter effect is a natural extension of this model.

(7) There is some evidence that the AAE or $w$ of mature soot in fact drops below unity or zero, respectively e.g., [19,34]. This was not explicitly considered in this work, where the anchor point was explicitly set such that the AAE = 1 for mature soot. One could extrapolate backwards, though this has certain implications for log-scaling of $w$, which goes negative.

Some of these limitations are related to effects that are secondary or that the expression remains sufficiently accurate as an empirical expression that the limitations do not meaningfully deteriorate the utility of such a model. However, it also implies the bounds of the model (e.g., the model will not hold well into the ultraviolet region).

# H. Discussion: Simple forcing efficiency (SFE)

The SFE can be defined relative to [43]

$$\frac{\mathrm{dSFE}}{d\lambda} = -\frac{1}{4}\frac{dS}{d\lambda}\tau_{\mathrm{atm}}^{2}\left(1-F_c\right)\left[2(1-a_{\mathrm{s}})^2\beta\cdot\mathrm{MSC}-4a_{\mathrm{s}}\cdot\mathrm{MAC}\right], \tag{H1}$$

where SFE is the simple forcing efficiency [W/g], $\mathrm{d}S/\mathrm{d}\lambda$ is the solar irradiance, $\tau_{\mathrm{atm}}$ is the atmospheric transmission (~0.79), $F_{\mathrm{c}}$ is the cloud fraction (~0.6), $a_{\mathrm{s}}$ is the surface albedo (~0.19), $\beta$ is the backscatter fraction, and MSC and MAC are the mass scattering and absorption cross sections [$\mathrm{m^2/g}$]. The solar irradiance, which is taken from the ASTM G173-03 Reference Spectra. SFE is obtained by integrating over wavelength.

Noting that the integrand is separable into scattering and absorption contributions:

$$\mathrm{SFE} = -\int_0^\infty \frac{1}{2}\frac{dS}{d\lambda}\tau_{\mathrm{atm}}^{2}\left(1-F_c\right)(1-a_{\mathrm{s}})^2\beta\cdot\mathrm{MSC}\cdot\mathrm{d}\lambda + \int_0^\infty \frac{dS}{d\lambda}\tau_{\mathrm{atm}}^{2}\left(1-F_c\right)a_{\mathrm{s}}\cdot\mathrm{MAC}\cdot\mathrm{d}\lambda. \tag{H2}$$

We consider the simplified case where only the absorption changes and reference it to the case of no absorption (MAC = 0 $\mathrm{m^2/g}$) [69]. We also assume that the albedo and cloud cover do not change with wavelength and can be pulled out of the integrand. Neither of these assumptions is precisely true, but they are practical for making rough statements about SFE. In this case,

$$\Delta\mathrm{SFE} = \int_0^\infty \frac{dS}{d\lambda}\tau_{\mathrm{atm}}^{2}\left(1-F_c\right)a_{\mathrm{s}}\cdot\mathrm{MAC}\cdot\mathrm{d}\lambda, \tag{H3}$$

where MAC is the MAC predicted by our model and $\mathrm{MAC_{soot}}$ ~ 8 $\mathrm{m^2/g}$ is the MAC for mature soot. We define a combined function incorporating the various quantities in the absorption term,

$$f_{\mathrm{sol}} = \frac{dS}{d\lambda}\tau_{\mathrm{atm}}^{2}\left(1-F_c\right)a_{\mathrm{s}}, \tag{H4}$$

keeping the albedo separate, such that

$$\Delta\mathrm{SFE} = \int_0^\infty f_{\mathrm{sol}}\cdot\mathrm{MAC}\cdot\mathrm{d}\lambda. \tag{H5}$$

One can also define a solar-weighted MAC by weighting the MAC at different wavelengths with the solar spectrum,

$$\mathrm{MAC_{sol}} = \frac{1}{F_{\mathrm{sol}}}\int_0^\infty f_{\mathrm{sol}}\cdot\mathrm{MAC}\cdot\mathrm{d}\lambda, \tag{H6}$$

where the denominator,

$$F_{\mathrm{sol}} = \int_0^\infty f_{\mathrm{sol}}\cdot\mathrm{d}\lambda \sim 30\ \mathrm{W/m^2}, \tag{H7}$$

normalizes the weighting by the solar spectrum. This has a simple linear relationship with $\Delta\mathrm{SFE}$, Eq. (H3), where normalizing by $C_{\mathrm{sol}}$ gives,

$$\Delta\mathrm{SFE} = C_{\mathrm{sol}}\left(\mathrm{MAC_{sol}}-\mathrm{MAC_{sol,soot}}\right), \tag{H8}$$

where $\mathrm{MAC_{sol,soot}}$ is the solar-weighted MAC for mature soot.

# I. Discussion: Excess mass factor

The excess mass factor is defined as

$$\gamma_\lambda = \frac{\mathrm{MAC}_{\mathrm{soot},\lambda}}{\mathrm{MAC}_\lambda}, \tag{I1}$$

where $\mathrm{MAC}_{\mathrm{soot},\lambda}$ is the relative light absorption of mature soot at a given wavelength, and $\mathrm{MAC}_\lambda$ is the measured MAC at that same wavelength. We can predict $\mathrm{MAC}_\lambda$ with our model by converting $k_\lambda$ to $\mathrm{MAC}_\lambda$. In this case,

$$\gamma_\lambda = \frac{\mathrm{MAC}_{\mathrm{soot},\lambda_{\mathrm{ref}}} \left[ 1 - 2R_1 \left( \lambda/\infty \right) + M_{-1}^2 R_2 \left( \lambda/\infty \right)^2 \right]}{\mathrm{MAC}_{\mathrm{soot},\lambda_{\mathrm{ref}}} \Phi \left( \zeta_0 \right) \left[ 1 - 2R_1 \left( \lambda/\langle \lambda_{\mathrm{g}} \rangle \right) + M_{-1}^2 R_2 \left( \lambda/\langle \lambda_{\mathrm{g}} \rangle \right)^2 \right]}, \tag{I2}$$

where $\lambda_{\mathrm{g}} = \infty$ and $\Phi(\zeta_0) = 1$ are applied to the numerator, which corresponds to mature soot. Thus,

$$\gamma_\lambda = \frac{1}{\Phi \left( \zeta_0 \right) \left[ 1 - 2R_1 \left( \lambda/\langle \lambda_{\mathrm{g}} \rangle \right) + M_{-1}^2 R_2 \left( \lambda/\langle \lambda_{\mathrm{g}} \rangle \right)^2 \right]}, \tag{I3}$$

Substituting $\zeta_0$, one obtains an explicit expression for the excess mass factor:

$$\gamma_\lambda = \left\{ \Phi \left( \frac{\ln \left( \lambda/\langle \lambda_{\mathrm{g}} \rangle \right)}{\ln \sigma_{\mathrm{g}}} - \frac{1}{2} \left( \ln \sigma_{\mathrm{g}} \right) \right) \left[ 1 - 2R_1 \left( \lambda/\langle \lambda_{\mathrm{g}} \rangle \right) + M_{-1}^2 R_2 \left( \lambda/\langle \lambda_{\mathrm{g}} \rangle \right)^2 \right] \right\}^{-1}. \tag{I4}$$

For $\sigma_{\mathrm{g}} = 0$, this simplifies to

$$\gamma_\lambda = \left( 1 - \frac{\lambda}{\lambda_{\mathrm{g}}} \right)^{-2} \cdot \frac{1}{\Theta \left( \lambda_{\mathrm{g}} - \lambda \right)} \tag{I5}$$

or

$$\gamma_\lambda = \left( \frac{\lambda_{\mathrm{g}}}{\lambda_{\mathrm{g}} - \lambda} \right)^2 \cdot \frac{1}{\Theta \left( \lambda_{\mathrm{g}} - \lambda \right)}, \tag{I6}$$

where $\Theta(\cdot)$ is the Heaviside function. This is the simpler version shown in the main text.